\documentclass[
    reprint,
    superscriptaddress,
    amsmath,
    amssymb,
    aps,
    pra,
    footinbib,
    floatfix
]{revtex4-2}

\usepackage{graphicx}
\usepackage[separate-uncertainty = true, multi-part-units=single]{siunitx}
\usepackage{dcolumn}
\usepackage{bm}
\usepackage{xcolor}
\usepackage{bigints}
\usepackage{mathtools}

\usepackage[mathlines]{lineno}

\usepackage{hyperref}
\usepackage{cleveref}

\newcommand{\addrOng}{
    Optical Nanomaterials Group,
    Institute for Quantum Electronics,
    ETH Zurich, CH-8093 Zurich, Switzerland
}

\newcommand{\addrQC}{
    Quantum Center,
    ETH Zurich, CH-8093 Zurich, Switzerland
}

\footnotetext{These authors contributed equally to this work}

\preprint{AIP/123-QED}

\begin{document}

\title{Integrated Phase Locking of Squeezed Light}

\author{Tummas Napoleon Arge$^{\dagger}$}
\affiliation{\addrOng}
\author{Odiel Hooybergs$^{\dagger}$}
\affiliation{\addrOng}
\author{Michelle Schweizer$^{\dagger}$}
\affiliation{\addrOng}
\author{Iven F. Welp}
\affiliation{\addrOng}
\author{Hiroko Tomoda}
\affiliation{\addrOng}
\author{Jost Kellner}
\affiliation{\addrOng}
\author{Peter Clements} 
\affiliation{\addrQC}
\author{Robert J. Chapman}
\email{rchapman@ethz.ch}
\affiliation{\addrOng}
\author{Rachel Grange}
\affiliation{\addrOng}

\begin{abstract} 
    Integrated quantum photonics has enabled record squeezed light generation, yet its precise observation demands phase locking of the pump for its generation and local oscillator for homodyne detection.
    This remains an outstanding challenge without limiting the available pump power or introducing additional optical loss.
    Here, we present a new phase lock based on frequency doubling to interfere the local oscillator with the pump, and sideband generation to avoid low frequency noise.
    We implement our lock on thin-film lithium niobate using periodically poled waveguides and electro-optic phase modulators, achieving \SI{10.8}{mrad} rms phase noise and \SI{12}{hours} of operation.
    We verify our approach by continuously probing \SI{-2.1}{dB} of on-chip squeezed vacuum.
    Our technique does not degrade the squeezed light or limit the available pump power, which are essential for continuous variable quantum photonics.
    
\end{abstract}

\maketitle

\section{Introduction}

Squeezed states of light with uncertainty below the standard quantum limit (SQL) enable phase sensitivities beyond those achievable with even the most coherent classical lasers.
Squeezed light has applications across quantum technologies as a resource for room-temperature quantum computing \cite{aghaee_rad_scaling_2025,larsen_deterministic_2019,asavanant_generation_2019,madsen_quantum_2022}, for sensing gravitational waves with higher precision than classical light \cite{capote_advanced_2025,aasi_enhanced_2013}, and for extending the range of quantum communication protocols \cite{nguyen_practical_2026,madsen_continuous_2012,walsh_all-gaussian_2026}.
At optical frequencies, squeezed light can be produced by parametric amplification in second-order nonlinear materials such as lithium niobate, where a pump laser with frequency $2\omega$ suppresses vacuum fluctuations in one quadrature below the SQL at frequency $\omega$.
Many applications demand a sufficient level of squeezing, measured in decibels, for example fault-tolerant quantum computing requires \SI{-12}{dB} \cite{larsen_fault-tolerant_2021, bourassa_blueprint_2021} and LIGO uses up to \SI{-17}{dB} for enhanced gravitational wave detection \cite{capote_advanced_2025}.
The level of squeezing below the SQL is commonly verified with homodyne detection.
The squeezed light interferes with a reference laser, the local oscillator (LO), at a beamsplitter and the difference in output intensities isolates the interference term, revealing the quadrature fluctuations of the quantum light.
Measuring very high squeezing requires exquisite phase control of the LO relative to the squeezed quadrature to avoid introducing noise from the orthogonal quadrature that, due to Heisenberg's uncertainty principle, is proportionally anti-squeezed.

Many applications of continuous variable (CV) quantum photonics require larger systems including multiple squeezers, high-speed reconfigurable linear optic circuits, and single-photon and homodyne detection \cite{aghaee_rad_scaling_2025}.
This necessitates the transition from free-space optical setups to integrated photonics, where waveguides route light on centimeter-scale photonic integrated circuits.
Beyond compact footprint, the high optical confinement in nanophotonic waveguides increases the nonlinear efficiency for squeezed light generation, while facilitating high-speed electro-optic phase control and providing circuit-wide phase stability.
Previously, silicon-based CV quantum photonics was investigated with third-order nonlinear squeezed vacuum sources, but parasitic nonlinear processes can degrade squeezing performance and the lack of electro-optic effect precludes high-speed circuits \cite{aghaee_rad_scaling_2025,zhang_squeezed_2021,larsen_integrated_2025}.
Recently, thin-film lithium niobate (TFLN) has given rise to ultra-fast electro-optic modulators \cite{wang_integrated_2018}, highly efficient second-order nonlinear interactions \cite{wang_ultrahigh-efficiency_2018,lu_periodically_2019}, and record on-chip squeezing below the SQL of up to \SI{-18}{dB} \cite{karnik_18-db_2026}.
Performing both squeezing and homodyne interference on-chip leverages the intrinsic phase stability of photonic integrated circuits, but injecting the pump and LO lasers through free-space or optical fibers leads to phase drifts as a result of thermal and strain variations. 
Together with optical loss, the phase instability reduces the observable squeezing, often to the sub-dB level. 

Here, we introduce a new method for phase locking the pump and local oscillator, and demonstrate it in a TFLN CV photonic integrated circuit.
Our technique combines frequency doubling, electro-optic side-band generation, and feedback to stabilize the relative phase of the LO to the pump laser.
The remaining pump laser generates squeezed vacuum in a periodically poled TFLN waveguide before homodyne interference with the remaining LO at an on-chip beamsplitter.
We measure \SI{10.8}{mrad} root-mean-square (rms) phase stability and continuous operation over \SI{12}{hours}, and lock the LO to the squeezed quadrature for uninterrupted measurements.
Our approach adds no loss to the quantum light, has a measurement up-time close to \SI{100}{\percent}, does not limit the available pump power, and could scale to larger circuits with only a single phase lock.

\begin{figure}[!htbp]
    \centering
    \includegraphics[width=\linewidth]{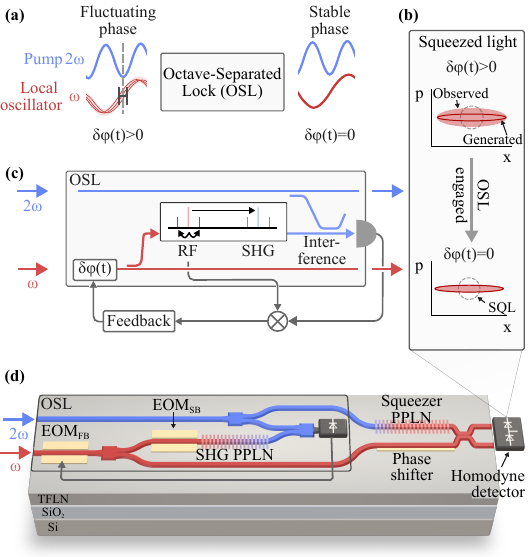}
    \caption{\textbf{Concept of the octave-separated lock (OSL)} 
    \textbf{(a)} The OSL stabilizes the relative phase $\delta\varphi(t)$ between the pump and LO.
    \textbf{(b)} Phase noise reduces the observable squeezing by mixing anti-squeezed light into the measured quadrature. Engaging the OSL reduces phase noise increasing the level of measurable squeezing. SQL: Standard quantum limit. 
    \textbf{(c)} Working principle of the OSL. Sideband generation and second harmonic generation allows for the interference of the pump and LO away from low frequency technical noise. Feedback via a feedback controller stabilizes the relative phase on chip.
    \textbf{(d)} We implement the OSL on a TFLN photonic circuit including EOMs and periodically poled waveguides, squeezed light generation and homodyne interference. The OSL is contained within the gray countour on the chip. }
    \label{fig:fig1}
\end{figure}

\begin{figure*}[!t]
    \centering
    \includegraphics[width=\linewidth]{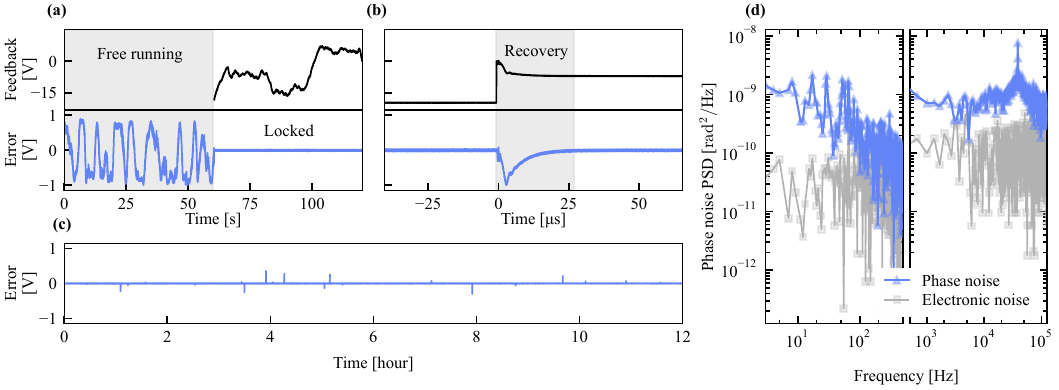}
    \caption{\textbf{Performance of the octave-separated lock} 
    \textbf{(a)} Error signal (black) and feedback voltage (blue) before and after engaging the OSL. 
    \textbf{(b)} Recovery of the lock after exceeding the limit of the feedback voltage.
    \textbf{(c)} Long-term stability of the OSL over \SI{12}{hours}. During the measurement, the lock automatically resets and reacquires the phase-locked state following $340$ recovery events, corresponding to a total unlocked time of $\sim\SI{14}{\ms}$. 
    \textbf{(d)} Residual phase-noise power spectral density (PSD), ${S_\phi(f)}$, obtained by calibrating the error-signal spectrum using a known phase modulation. For the low frequency measurement a resolution bandwidth and video bandwidth of \SI{1}{\Hz} was used, while for the high frequency measurements \SI{10}{\Hz} was used.}
    \label{fig:fig2}
\end{figure*}

\section{Octave-separated lock}

Precise phase locking of two octave-separated lasers is paramount for measuring high levels of squeezing, where phase fluctuations introduce anti-squeezed light into the measured quadrature. 
Photonic integrated circuits provide excellent phase stability, however, the pump laser at frequency $2\omega$ and the LO at frequency $\omega$ are injected from external sources via fiber optics or free-space coupling where environmental changes, such as temperature and strain, cause relative phase fluctuations between the two laser beams.
Several approaches have been explored to stabilize the relative phase between pump and LO, including coherent reference fields \cite{kashiwazaki_over-8-db_2023,lohmann_integrated_2026,stefszky_lithium_2023,domeneguetti_fully_2023, hirota_generation_2026,konno_logical_2024, larsen_integrated_2025}, quantum noise locking \cite{mckenzie_squeezing_2004, mckenzie_quantum_2005,herzog_optical_2006}, and on-chip pump generation \cite{stokowski_integrated_2023, park_single-mode_2024}. 
However, these locking schemes have inherent limitations, such as additional optical loss in the squeezed light path, restricted measurement times, excess noise in the measured quadrature, or limited on-chip pump power.

We introduce a new method for locking the phase between the pump laser and LO, an octave-separated lock (OSL) shown in Fig.~\ref{fig:fig1}(a). 
It enables near-continuous measurement of squeezed vacuum in a controlled quadrature without limiting the available pump power or introducing additional loss to the quantum circuit.
Without locking, the observed squeezing is reduced due to phase noise between the pump and LO, whereas the OSL enables the observed squeezing to approach the generated squeezing, as illustrated in Fig.~\ref{fig:fig1}(b).

To demonstrate the OSL, we utilize the TFLN integrated photonics platform that enables efficient nonlinear three-wave-mixing in periodically poled waveguides (PPLN) and fast electro-optic phase modulators (EOMs). 
The OSL, illustrated in Fig.~\ref{fig:fig1}(c), operates in four stages.
Firstly, part of the LO is tapped off on-chip and RF sidebands are generated, which are necessary to avoid low-frequency noise in the feedback signal.
Secondly, the modulated LO is up-converted by second harmonic generation (SHG). 
This signal then interferes with a portion of the pump laser at an on-chip beamsplitter and is detected with a photodiode.
Lastly, the electrical signal is demodulated at the RF frequency to generate an error signal that is injected into a feedback loop and the phase $\delta\varphi(t)$ is stabilized with an EOM. 
A theoretical description of the OSL is given in Section \ref{sup:principle} of the Supplementary Material.

The schematic of the TFLN OSL is shown in Fig~\ref{fig:fig1}(d) and details of the fabrication are given in Section \ref{sup:Fabrication} of the Supplementary Material. 
We couple the pump at wavelength \SI{775.06}{nm} and the LO at wavelength \SI{1550.12}{nm} from a narrow-linewidth continuous wave (CW) laser to our device using optical fibers. 
The LO is split at a beamsplitter and \SI{5}{MHz} sidebands are generated at one output using EOM$_{\rm SB}$ before up-conversion to \SI{775.06}{nm} by the \SI{2}{mm}-long SHG PPLN. 
The pump laser is also split at a beamsplitter and one output is interfered with the up-converted LO before detection with a photodiode.
The photodiode signal is demodulated by the RF at \SI{5}{MHz} and the output error signal is sent to a feedback controller which applies a voltage to EOM$_{\rm FB}$ on the chip at the LO input (details in Section \ref{sup:EO_control} of the Supplementary Material). 
At this stage, the relative phase of the pump and LO is locked for all subsequent parts of the device.
The second output of the pump beamsplitter is coupled to the squeezer PPLN waveguide that generates squeezed vacuum, while the second output of the LO beamsplitter acts as the reference in the homodyne detection, with a thermo-optic phase shifter selecting the measurement quadrature.
Our approach is tailored for photonic integrated circuits which provide inherent on-chip phase stability and therefore scaling to multiple squeezers requires only a single lock.

Before measuring squeezed light, we first experimentally demonstrate the working principle of OSL. 
When the OSL is not active, the relative phase of the pump and LO drifts due to temperature and strain variations in the optical fibers, resulting in random fluctuations in the measured error signal.
After activating the OSL and applying the feedback voltage to EOM$_{\rm FB}$, the relative phase between the pump and the LO is stabilized, resulting in an error signal close to zero.
Figure \ref{fig:fig2}(a) shows the error signal and feedback voltage for one minute with the lock deactivated, and one minute after the lock has been engaged. 
Before engaging the lock, the relative phase drifts by multiple cycles, however, the error signal is bounded to $\SI{\pm 1}{V}$ by the sinusoidal interference response.
When the OSL is activated and the feedback voltage is applied to EOM$_{\rm FB}$, the relative phase between the pump and the LO is stabilized, resulting in an error signal close to zero. 
For the highest sensitivity, we chose to operate our lock at the set point of \SI{0}{V}, corresponding to the steepest slope of the sinusoidal phase response.
The feedback voltage is amplified between $\pm\SI{15.8}{V}$ to allow $\sim\pm3.5\pi$ phase modulation, which is convenient for locking on long time scales.
Although the OSL can in principle stay active indefinitely, our limited feedback voltage is occasionally not sufficient for the phase fluctuations we observe experimentally.
When the feedback voltage exceeds the maximum range, the OSL unlocks.
In these events, we reset the integrator of the PID controller in the feedback loop, bringing the feedback close to \SI{0}{V} and the PID loop reactivates, quickly recovering the phase within tens of microseconds, as shown in Fig. \ref{fig:fig2}(b).
This routine substantially reduces the unlocked time by setting the feedback voltage near the center of its operating range.
Figure \ref{fig:fig2}(c) shows the error signal recorded with the OSL active over \SI{12}{hours} of continuous operation.
We recorded 340 reset events, resulting in a total measurement downtime of only $\sim\SI{14}{ms}$.
\newpage
For measurements of highly squeezed vacuum, the residual fluctuations of the phase directly determine how much anti-squeezed noise is coupled into the measured squeezed quadrature. 
We therefore quantify the residual phase noise from the spectrum of the error signal during locking, plotting the power spectral density in Fig.~\ref{fig:fig2}(d). 
The measured noise is converted to phase noise using the calibrated response around the lock point, obtained by applying a known phase modulation to EOM$_{\rm SB}$ \cite{dooley_phase_2015}. 
We plot two different frequency ranges to capture both the low- and high-frequency response of the feedback system. 
At low frequencies, where the free-running phase noise is the largest, the OSL suppresses the fluctuations to below the electronic noise floor. 
At higher frequencies, a residual feature around \SI{30}{kHz} originates from excess noise in the feedback electronics. 
Integrating the calibrated power spectral density ${S_{\phi}(f)}$ over the measured bandwidth, $\sigma_{\phi}=\sqrt{\int_{}{S_{\phi}(f)}\mathrm{d}f}$, results in \SI{10.8}{mrad} rms residual phase noise.
The low residual phase noise is comparable to state-of-the-art phase locking implementations \cite{kashiwazaki_over-8-db_2023,hirota_generation_2026}, without degrading the squeezed light or limiting the available pump power.

\section{Phase stable measurement of squeezed light}

\begin{figure}[b]
    \centering
    \includegraphics[width=\linewidth]{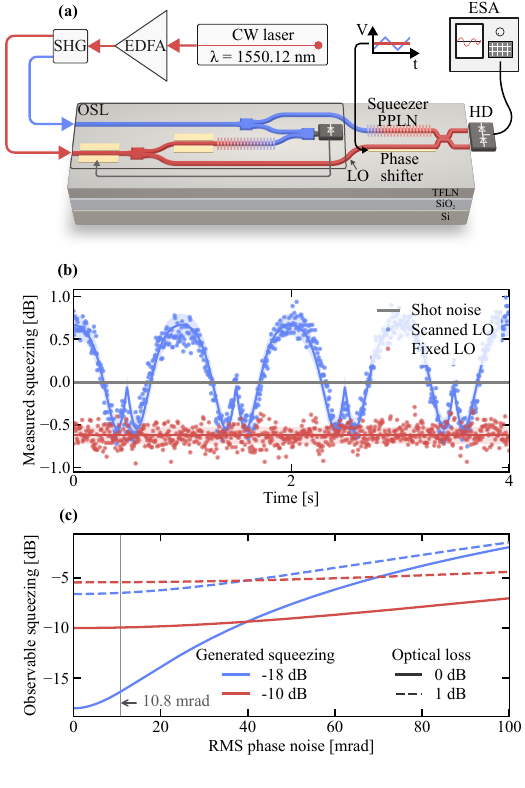}
    \caption{\textbf{Phase locked measuring of squeezed light.} 
    \textbf{(a)} Schematic of the setup for generating and detecting squeezed light using the OSL. EDFA: erbium doped fiber amplifier, HD: homodyne detector. 
    \textbf{(b)} Zero-span measurement of the squeezed light with the OSL engaged. 
    In blue the LO is scanned at \SI{0.5}{Hz} and in red the LO is fixed to the squeezed quadrature.
    The noise power is measured at a \SI{3.6}{MHz} sideband.
    Noise power traces are acquired on the ESA with resolution bandwidth of \SI{300}{kHz} and video bandwidth of \SI{10}{Hz}. 
    \textbf{(c)} Simulated observable squeezing against phase noise with different total optical loss.}
    
    \label{fig:fig3}
\end{figure}

Having established that the OSL can stabilize the phase between the pump light and LO, we apply this technique to measure squeezed vacuum generated on the same chip.
In the experimental setup shown in Fig. \ref{fig:fig3}(a), a narrow linewidth CW laser at \SI{1550.12}{nm} is amplified and a component is frequency-doubled in an external SHG module, providing the pump at \SI{775.06}{nm}. 
The pump light is coupled to the chip using an optical fiber and split into two paths, directing \SI{92}{\%} ($\sim\SI{35}{\mW}$) of the pump to the squeezer and \SI{8}{\%} ($\sim\SI{3.0}{\mW}$) to the OSL. 
Similarly, the LO light is coupled to the chip and split with \SI{93}{\%} ($\sim\SI{80}{\mW}$) directed to the OSL and \SI{7}{\%} ($\sim\SI{6.0}{\mW}$) used as the reference for the homodyne detector.
The squeezed light is generated in a \SI{7}{mm}-long PPLN waveguide and subsequently interfered with the phase stabilized LO.
An additional thermo-optic phase shifter provides control over the quadrature, measured on a custom homodyne detector and read out using an electronic spectrum analyzer (ESA). 
The full description of the experimental setup is given in Section \ref{sup:Setup} of the Supplementary Material.

Figure \ref{fig:fig3}(b) shows homodyne measurements of squeezed vacuum with the OSL engaged. 
The blue trace shows a zero span measurement when scanning the LO phase using a \SI{0.5}{Hz} triangular signal, allowing us to probe the squeezed quadrature of light below the SQL and the correspondingly anti-squeezed light above the SQL. 
We measure squeezing and anti-squeezing levels of \SI{-0.55}{dB} and \SI{0.76}{dB}, respectively.
The red trace shows a stable measurement probing the squeezed quadrature, maintaining the minimum \SI{-0.55}{dB} squeezing level below the SQL, which is only possible with active phase stabilization enabled by the OSL.
The measured data are fitted using a model that includes the residual phase noise of \SI{10.8}{mrad} and a total loss after the squeezer of \SI{5.1}{dB}, resulting in an inferred on-chip squeezing level of \SI{-2.1}{dB}, matching the phase-sensitive amplification of the squeezer measured in the preliminary experiments (see Section \ref{sup:gain} of the Supplementary Material). 
The majority of the optical loss (\SI{-3.7}{dB}) stems from the gratings that couple the light from the chip through optical fibers to the balanced homodyne detector.
An overview of the total loss budget is given in Section \ref{sup:loss} of the Supplementary Material. 

\section{Discussion}

We have demonstrated a novel architecture for phase locking the pump and LO in integrated CV quantum photonic circuits.
Our OSL overcomes inherent limitations of existing phase locking techniques, which either constrain squeezed light generation, compromise the resulting quantum state, or restrict the available measurement time.
These methods often include injecting a coherent reference field into the squeezed light source, enabling stabilization through phase-sensitive optical parametric amplification (OPA), measured through a tap-off port. 
This introduces additional loss and limits the available measurement time by alternating between squeezed light detection and phase locking \cite{kashiwazaki_over-8-db_2023,stefszky_lithium_2023, domeneguetti_fully_2023, lohmann_integrated_2026}.
These limitations can be circumvented by phase locking a frequency-shifted reference field, first to the pump using a separate OPA process and subsequently to the LO via the homodyne signal \cite{hirota_generation_2026}.
This approach requires a second phase lock and introduces coherent excitations into the quantum channel, which is detrimental for more advanced CV quantum information processing protocols, such as non-Gaussian state generation \cite{konno_logical_2024, larsen_integrated_2025}.
Another method, quantum noise locking, exploits dithering of the LO phase to derive an error signal directly from the quadrature noise \cite{mckenzie_squeezing_2004, mckenzie_quantum_2005,herzog_optical_2006}, but the phase modulation mixes anti-squeezing into the measured quadrature, limiting the observable squeezing \cite{dean_practical_2026}.

In integrated photonics, phase stability can be maintained by producing the pump light from the LO through on-chip SHG, however, the achievable pump power is constrained by the available LO power and the nonlinear conversion efficiency.
In addition, strong on-chip suppression of the unconverted LO remains challenging and can pollute the squeezed vacuum \cite{stokowski_integrated_2023, park_single-mode_2024}.
Other CV quantum experiments are free-running without locking by rapidly scanning the LO phase to mitigate the impact of slow phase drift \cite{lenzini_integrated_2018}.
This precludes continuous measurements of a particular quadrature, and higher frequency noise still limits the observable squeezing \cite{arge_demonstration_2025, shi_squeezed_2025, karnik_18-db_2026}.

We have demonstrated the OSL on a TFLN photonic integrated circuit, providing near-continuous locking of the pump laser to the LO with low rms phase noise of \SI{10.8}{mrad} over long timescales, and without the drawbacks of other locking schemes.
We validated the capabilities of the OSL through stable probing of the squeezed quadrature in a homodyne measurement, inferring \SI{-2.1}{dB} of on-chip squeezing.
In Fig. \ref{fig:fig3}(c) we plot the impact of phase noise on the observable squeezing for two levels of highly squeezed vacuum.
We also plot the level of observable squeezing with \SI{1}{dB} total optical loss, illustrating the need to simultaneously minimize phase noise and optical loss. 
Effective phase noise mitigation is therefore particularly important for applications that require both high levels of squeezing and long-term operation, such as fault-tolerant quantum computing \cite{larsen_fault-tolerant_2021}.
Our phase locking approach is tailored for $\chi^{(2)}$ integrated photonics, such as thin film lithium niobate and lithium tantalate \cite{wang_lithium_2024, zhang_ultrabroadband_2025}.
In particular, TFLN has emerged as a promising platform for CV quantum photonics given its strong optical nonlinearity, low loss waveguides and fast electro-optic switching \cite{aghaee_rad_scaling_2025, maeder_thin-film_2026}.
Combining current state-of-the-art TFLN squeezed light sources achieving \SI{-18}{dB} with the \SI{10.8}{mrad} rms phase noise of the OSL, we have the potential to measure \SI{-16.3}{dB} of squeezing, assuming no optical loss in the quantum circuit \cite{karnik_18-db_2026, dean_practical_2026}.
Integrating the OSL with low loss waveguides, high chip-to-fiber collection efficiency, and efficient homodyne detectors will enable levels of squeezing above the fault-tolerant threshold for quantum computing \cite{bourassa_blueprint_2021, chen_high-performance_2024, nehra_few-cycle_2022}.

\subsection*{Acknowledgments}
We thank Alessandra Sabatti for fruitful discussions regarding the PPLN. 
We acknowledge support for characterization of our samples from the Scientific Center of Optical and Electron Microscopy ScopeM and from the cleanroom facilities BRNC and FIRST of ETH Zurich.
R.G. acknowledges support from the Swiss National Science Foundation under the Sinergia Program  (Project Number CRSII5$\_$206008) and the NCCR Precision (Project Number 229299).
R.J.C. acknowledges support from the Swiss National Science Foundation under the Ambizione Fellowship Program (Project Number 208707) and support from an ETH Research Grant.
H.T. acknowledges financial support from Japan Society for the Promotion of Science (JSPS) Overseas Research Fellowships (Project Number 202660247).

\subsection*{Disclosures}
The authors declare no conflicts of interest.

\subsection*{Author contributions}
T.N.A and R.J.C. conceived the project. M.S. fabricated the devices. I.W. performed numerical simulations with assistance from J.K.. M.S. and I.W. designed the chip. T.N.A, O.H. and I.W. performed preliminary measurements. T.N.A and O.H. built the experimental setup and performed the experiments with help from J.K., H.T., M.S. and R.J.C.. O.H. and P.C. designed, built, and tested the homodyne detector. T.N.A., O.H. and R.J.C. wrote the manuscript together with input from all authors. R.G. and R.J.C. supervised the project. 


\clearpage

\section*{Supplementary Material}
\renewcommand\thefigure{S\arabic{figure}}    
\setcounter{figure}{0}
\setcounter{section}{0}

\subsection{Theoretical description of the OSL}\label{sup:principle}
The purpose of the OSL is to lock the relative phase $\delta \varphi(t)$ between the pump light $E_{\mathrm{SH}}(t)$ at the second harmonic frequency $2\omega$ and the LO light $E_{\mathrm{FH}}(t)$ at the fundamental harmonic frequency $\omega$:
\begin{gather}
    \begin{cases}
        E_{\mathrm{SH}}(t) = A e^{i2\omega t}, \\
        E_{\mathrm{FH}}(t) = B e^{i(\omega t+\delta \varphi(t))},
    \end{cases}
    \label{eq:eq1}
\end{gather}
where $A$ and $B$ are the power-normalized amplitudes of the light fields.
First, EOM$_{\rm SB}$ modulates the phase of the fundamental harmonic light $E_{\mathrm{FH}}(t)$ by sinusoidal voltage $V_{\mathrm{SB}} \sin(\Omega t)$ with frequency $\Omega$ as
\begin{equation}
    E_{\mathrm{FH}}^{\mathrm{SB}}(t) = B e^{i(\omega t+\alpha V_{\mathrm{SB}} \sin(\Omega t)+\delta \varphi(t))},
\end{equation}
where $\alpha V_{\mathrm{SB}} \sin(\Omega t)$ corresponds to this sinusoidal phase modulation. 
Second, phase-modulated light $E_{\mathrm{FH}}^{\mathrm{SB}}(t)$ passes through the SHG PPLN waveguide with conversion efficiency $\eta_{\mathrm{SHG}}$ in units $\mathrm{W}^{-1}$ and the upconverted output light is expressed as
\begin{align}
    E_{\mathrm{FH}}^{\mathrm{SB,SHG}}(t)
    &= \sqrt{\eta_{\mathrm{SHG}}}\left(E_{\mathrm{FH}}^{\mathrm{SB}}(t) \right) ^2\\
    &=\sqrt{\eta_{\mathrm{SHG}}}B^2 e^{i(2\omega t+2\alpha V_{\mathrm{SB}} \sin(\Omega t)+2\delta \varphi(t))}
\end{align}
Third, this light interferes with the second-harmonic light $E_{\mathrm{SH}}(t)$ in Eq.~\eqref{eq:eq1}, and the interference signal is collected by the photodiode, whose output voltage $V_\mathrm{PD}(t)$ is written as
\begin{align}
    &V_\mathrm{PD}(t)  \nonumber \\
    & \propto \left| E_{\mathrm{SH}}(t) + E_{\mathrm{FH}}^{\mathrm{SB,SHG}}(t)\right| ^2 \\
    &= \left| A e^{i2\omega t} + \sqrt{\eta_{\mathrm{SHG}}}B^2 e^{i(2\omega t+2\alpha V_{\mathrm{SB}} \sin(\Omega t)+2\delta \varphi(t))}\right| ^2 \\
    &= |A|^2 + \eta_{\mathrm{SHG}}|B|^4 \nonumber \\ 
    & \quad + 2\sqrt{\eta_{\mathrm{SHG}}}|A||B|^2 \cos\left[2\alpha V_\mathrm{SB} \sin(\Omega t)+2\delta\varphi(t) \right] \\
    &= |A|^2 + \eta_{\mathrm{SHG}}|B|^4 \nonumber \\
    & \quad
    + 2\sqrt{\eta_{\mathrm{SHG}}}|A||B|^2 \cos\left[2\alpha V_\mathrm{SB} \sin(\Omega t) \right] \cos\left[2\delta\varphi(t)\right] \nonumber \\
    & \quad - 2\sqrt{\eta_{\mathrm{SHG}}}|A||B|^2 
    \sin\left[2\alpha V_\mathrm{SB} \sin(\Omega t) \right] \sin\left[2\delta\varphi(t)\right].
    \label{eq:eq2}
\end{align}
Here, using the following formula of the Jacobi-Anger expansion:
\begin{equation}
    \begin{dcases}
        \cos(z \sin\theta) = J_{0}(z) + 2 \sum_{n=1} ^{\infty} J_{2n} (z) \cos \left[2n\theta\right], \\
        \sin(z \sin\theta) = 2 \sum_{n=1} ^{\infty} J_{2n-1} (z) \sin \left[(2n-1)\theta\right],
    \end{dcases}
\end{equation}
where $J_n$ is the $n$-th order Bessel function of the first kind, Eq.~\eqref{eq:eq2} can be written as
\begin{align}
    & V_\mathrm{PD}(t) \nonumber \\
    & \propto |A|^2 + \eta_{\mathrm{SHG}}|B|^4 \nonumber\\
    & \quad 
    + 2\sqrt{\eta_{\mathrm{SHG}}}|A||B|^2 \Bigg[ J_{0}(2\alpha V_\mathrm{SB}) \cos\left[2\delta\varphi(t)\right] \nonumber \\
    & \quad  +  2 \sum_{n=1} ^{\infty} J_{2n} (2\alpha V_\mathrm{SB}) \cos \left[2n \Omega t \right] \cos\left[2\delta\varphi(t)\right]  \nonumber \\
    & \quad  - 2 \sum_{n=1} ^{\infty} J_{2n-1} (2\alpha V_\mathrm{SB}) \sin \left[ (2n-1) \Omega t \right] \sin\left[2\delta\varphi(t)\right] \Bigg].
    \label{eq:eq3}
\end{align}
The target phase $\delta\varphi(t)$ is included in the third term of the above.
Here, to avoid the low-frequency noise in the control electronics, we extract $\delta\varphi(t)$ from the part of the third term oscillating at frequency $\Omega$.
By mixing this signal $V_{\mathrm{PD}} (t)$ in Eq.~\eqref{eq:eq3} with a sinusoidal wave at frequency $\Omega$ and filtering the mixer output by a low-pass filter, we obtain the OSL error signal $V_\mathrm{err}(t)$:
\begin{align}
    V_\mathrm{err}(t)
    &\propto 
    J_1(2\alpha V_{\mathrm{SB}})\sin[2\delta\varphi(t)]
    \\
    & \approx
    2 J_1(2\alpha V_{\mathrm{SB}})\delta\varphi(t). \label{eq:Bessel}
\end{align}
Near the locking point at $\delta\varphi(t)=0$, the error signal exhibits a linear response to small phase fluctuations, enabling active phase stabilization through feedback.
A PID controller processes the error signal $V_\mathrm{err}(t)$ and drives EOM$_{\rm FB}$ to compensate for these fluctuations.

\begin{figure*}[ht]
    \centering
    \includegraphics[width=\textwidth]{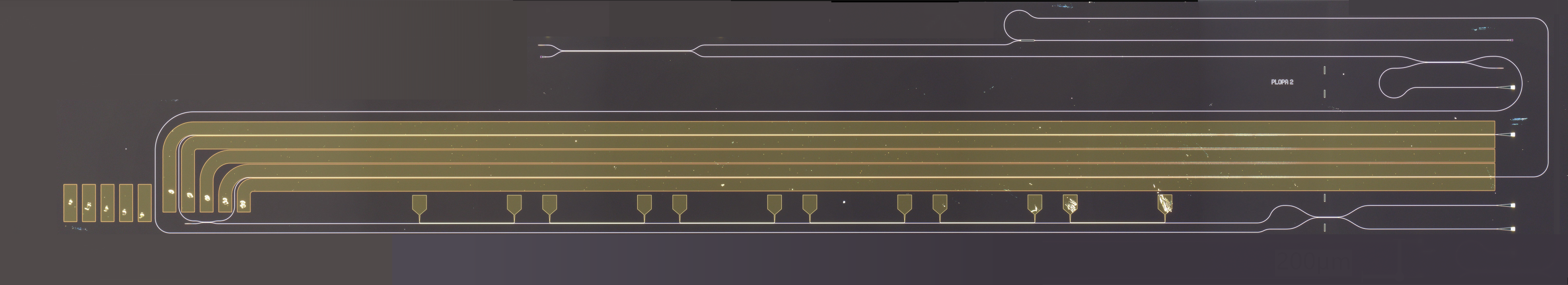}
    \caption{\textbf{Fabricated device.} Optical microscope image of the device used in the experiments, showing waveguides (white) and electrodes for EOMs and TOPS (gold).}
    \label{fig:chip_image}
\end{figure*}

\subsection{Chip fabrication}\label{sup:Fabrication}
The chip is fabricated using a commercially available thin-film lithium niobate wafer consisting of a \SI{300}{nm}-thick, \SI{5}{\%} MgO-doped LN layer on \SI{4.7}{\um} of SiO$_2$ on silicon.
Before patterning the waveguides, we periodically pole the film by patterning \SI{100}{nm}-thick Ti electrodes using electron-beam lithography (EBL), electron-beam evaporation and lift-off, and applying a high-voltage pulse to invert the ferroelectric domains. 
The electrodes are then removed in \SI{6}{\%} diluted hydrofluoric acid (HF). 
Next, the optical waveguides are defined in a second EBL step using a hydrogen silsesquioxane (HSQ) resist to transfer the pattern into the LN with an optimized argon-based etch. 
Redeposited material is removed by RCA cleaning, followed by buffered HF to strip the HSQ mask. Finally, we add two sets of electrodes. The RF electrodes are patterned by direct laser writing and formed by electron-beam evaporation of \SI{5}{nm} Cr and \SI{300}{nm} Au, followed by lift-off. The thermo-optic (TO) electrodes are patterned by EBL in a bilayer PMMA resist and consist of \SI{5}{nm} Cr and \SI{100}{nm} Au, also defined by lift-off. An optical image of the fabricated device can be seen in Fig.~\ref{fig:chip_image}

\begin{figure}[h]
    \centering
    \includegraphics[width=1\linewidth]{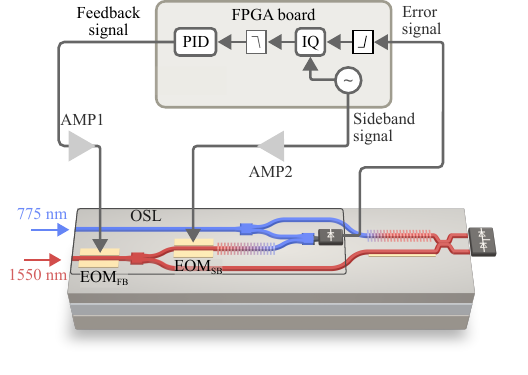}
    \caption{\textbf{Control electronics.} Control electronics to implement the OSL.}
    \label{fig:controlEl}
\end{figure}

\subsection{Electro-optic control}\label{sup:EO_control}

To implement the OSL an FPGA board is used together with RF amplifiers, as depicted in Fig. \ref{fig:controlEl}. The core control module of the experiment is a STEMlab 125-14 board that enables fast signal processing and low-latency feedback. It combines analog-to-digital and digital-to-analog converters with an integrated FPGA board, controlled by an open-source \textsc{PyRPL} software package, allowing for continuous phase stabilization. 

The board generates a MHz sine wave, that is sent to EOM$_{\rm SB}$ after an amplification using a Minicircuits ZHL-32A-S+ amplifier with a gain of 25 dB and bandwidth of 130 MHz. The interfered optical signal  is measured using a Thorlabs PDA36A2 photodiode with a 12 MHz bandwidth, generating an error signal. It is sent directly to the FPGA board where a high pass filter is applied to remove noise at DC. The signal enters a demodulation (IQ) module, where it is mixed with the MHz signal. The demodulated signal is sent to a PID module through a low-pass filter, set to a value below the MHz signal to capture as wide a bandwidth of noise as possible. The output of the PID module is sent to EOM$_{\rm FB}$ on the chip through a dual-rail operation amplifier with a gain of \SI{14}{dB} and a bandwidth of \SI{500}{kHz}. 

The phase of the demodulation is set manually by visibly maximizing the error signal in the \textsc{PyRPL} scope, while the parameters of the PID are optimized by observing the error signal and minimizing the noise. 

\begin{figure*}[ht]
    \centering
    \includegraphics[width=\textwidth]{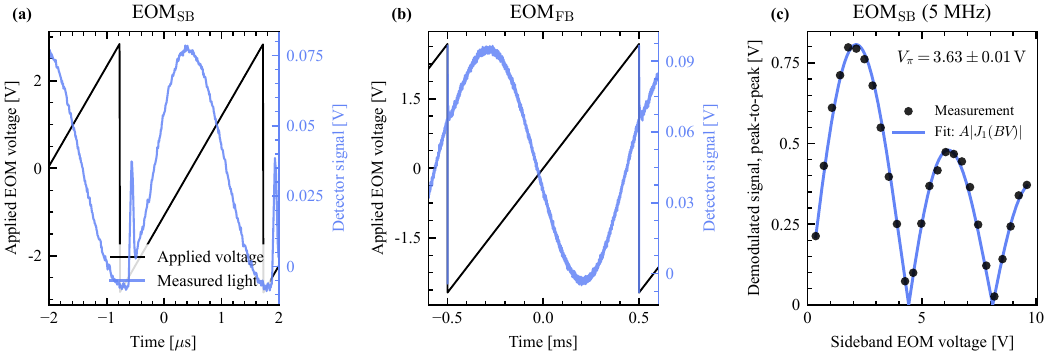}
    \caption{\textbf{Characterization of electro-optic modulators.} \textbf{(a)} EOM$_{\rm SB}$ driven with a sawtooth at \SI{0.4}{MHz}, with a peak-to-peak voltage of $V_\pi=\SI{4.5}{V}$  \textbf{(b)} EOM$_{\rm FB}$ driven with a sawtooth at \SI{1}{kHz}, with a peak-to-peak voltage of $V_\pi=\SI{4.5}{V}$  \textbf{(c)} Error-signal amplitude using the IQ module of the STEMlab 125-14 board.}
    \label{fig:EOM_sup}
\end{figure*}

The control of the phase relies on efficient electro-optic modulation. 
Figure \ref{fig:EOM_sup} shows the response of the two EOMs on the device, with Fig.~\ref{fig:EOM_sup}(a) showing EOM$_{\rm SB}$ and (b) showing EOM$_{\rm FB}$. 
We input both \SI{1550.12}{nm} and \SI{775.06}{nm} light, apply a sawtooth voltage to the EOMs (black lines), and measure the optical power after interference. 
This shows the intended interference of the two wavelengths, indicating a peak-to-peak voltage of $V_\pi=\SI{4.5}{V}$. Figure ~\ref{fig:EOM_sup}(c) shows the demodulated error signal amplitude plotted as a function of the EOM$_{\rm SB}$ drive voltage. It has the response of the first order Bessel function of the first kind, as expected from Eq. \eqref{eq:Bessel}. The slightly lower $V_\pi = \SI{3.6}{V}$ can be explained by the RF amplifier having a stronger amplification at MHz signals compared to \SI{100}{kHz}. 

\begin{figure*}[t]
    \centering
    \includegraphics[width=\textwidth]{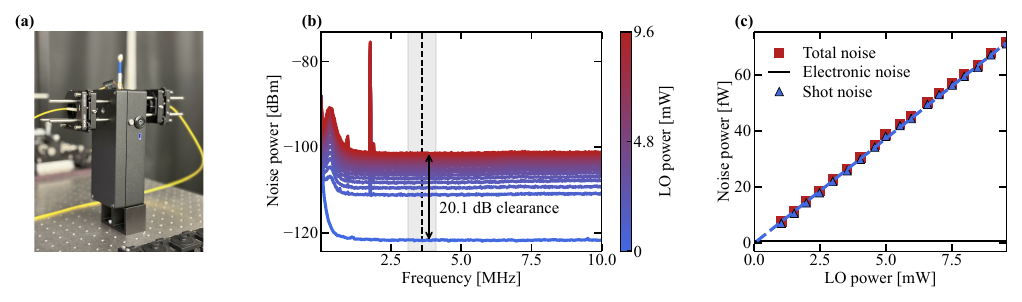}
    \caption{\textbf{Homodyne detector.} \textbf{(a)} Image of the custom built homodyne detector. \textbf{(b)} Noise power spectrum for vacuum input state and various LO input powers. The following ESA configuration was used to acquire these traces: \SI{100}{kHz} RBW, \SI{100}{Hz} VBW, n averages.  \textbf{(c)} Linear shot noise scaling in the \SI{1}{MHz} shaded region of panel (b) centered at \SI{3.6}{MHz} shows that the detector is shot noise limited.}
    \label{fig:homodyne}
\end{figure*}

\subsection{Experimental setup}\label{sup:Setup}
An NKT Adjustik X15 is used as the  CW seed laser  emitting light around \SI{1550.12}{nm}. An NKT BOOSTIK is used to amplify the light and pump an NKT HARMONIK SHG module. The module emits light in free space, where it passes through a combination of rotatable half-wave plates and polarization beam splitters to attenuate the light, before being collimated and collected in fibers. The \SI{775.06}{nm} light is collected in a SMF28 fiber, before going through a fiber polarization controller and being sent to the chip. A custom single fiber holder is mounted on a Thorlabs Nanomax stage to position the fiber. Similarly, the \SI{1550.12}{nm} light is collected in PM1550 fibers before going to an OZ Optics fiber array, held in place by a custom holder mounted on a Thorlabs Nanomax stage. 
The chip is placed on a custom copper mount on a ceramic heater that stabilizes the temperature of the chip to around $100^\circ~\mathrm{C}$ in order to tune the phase matching to the wavelength of the laser. 
The EOM electrodes are contacted with an RF probe, while the electrode for thermo-optic phase shifter (TOPS) is contacted with two needles.

\newpage
The squeezed light is measured on a homodyne detector, with the electronic signal being analyzed on a Siglent SSA3021x electronic spectrum analyzer. 
Figure \ref{fig:homodyne} (a) shows the custom built homodyne detector that was used to characterize the squeezed light. A focusing package (OZ Optics) mounted inside a kinematic mount couples the interfered light from each fiber to one of two photodiodes (Albis Optoelectronics PX05G3) with $>95\%$ internal quantum efficiency. The generated photocurrents are subtracted and amplified by a transimpedance amplifier (TIA). The TIA is based on an operational amplifier (Texas Instruments OPA855) with a $\SI{1}{k\Omega}$ feedback resistor. Characterization of a vacuum input state with different LO powers confirms that the detector is shot noise limited, shown in Figs.~\ref{fig:homodyne}(b) and (c). At a \SI{3.6}{MHz} sideband, the detector exhibits a shot noise clearance of \SI{20.1}{dB} for \SI{9.6}{mW} LO power.

\subsection{Parametric gain measurement}\label{sup:gain}
\begin{figure}[t]
    \centering
    \includegraphics[width=\linewidth]{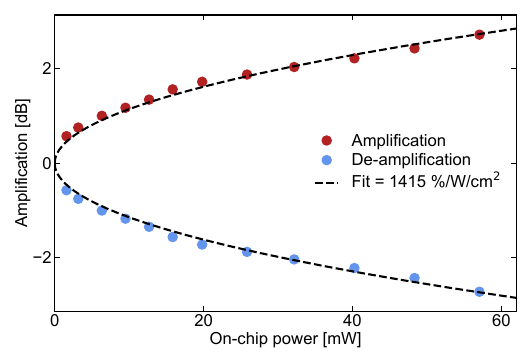}
    \caption{\textbf{Parametric gain:} The maximum (amplification) and minimum (de-amplification) of the second harmonic pump beam interacting with a weak seed fundamental harmonic beam.}
    \label{fig:gain_supp}
\end{figure}
To characterize the efficiency of the squeezer PPLN as an optical parametric amplifier, we measured the parametric gain. This is done by injecting a weak seed at a wavelength of \SI{1550.12}{nm} and amplifying it with a strong pump at \SI{775.06}{nm}. The gain is estimated by comparing the transmitted seed beam (0.25 mW on-chip) with and without the pump. When scanning the wavelength, the pump light interacts in and out of phase with the seed light, leading to an amplification or de-amplification of the beam. The maximum (amplification) and minimum (de-amplification) is plotted versus power in Fig. \ref{fig:gain_supp}. Increasing the pump power leads to a stronger parametric gain, with a symmetric behavior around zero \cite{dean_practical_2026}. The non-linear efficiency is estimated to be $\eta \approx 1415 \%/\mathrm{W/cm^2}$.

\subsection{Total loss budget}\label{sup:loss}
Any loss to the squeezed vacuum state severely reduces the measured squeezing level. From the end of the squeezer PPLN to the out-coupling grating, the light experiences a propagation loss of \SI{0.3}{dB}. The propagation loss of $\SI{\sim36}{dB/cm}$ is estimated by characterizing on-chip resonator structures. The directional coupler used to interfere the squeezed light and the LO has an imperfect 60:40 splitting ratio, resulting in an equivalent loss of 0.8 dB from balancing the homodyne detector. This is done by slightly misaligning the coupling to the photodiode. The homodyne detection system itself adds a loss of \SI{0.3}{dB}, including the mating sleeves connecting the output fiber from the chip and the fiber focusing package. The largest source of loss is the chip-to-fiber coupling, where the output grating adds a loss of \SI{3.7}{dB}. This results in a total loss of \SI{5.1}{dB}.

\end{document}